\documentclass[12pt,a4paper]{article}
\usepackage[margin=2.4cm]{geometry}
\usepackage{amsmath}
\usepackage{amssymb}
\usepackage{amsthm}
\usepackage{graphicx}
\usepackage{array}
\usepackage{booktabs}
\usepackage{tikz}
\usetikzlibrary{arrows.meta,positioning,calc}
\usepackage{xcolor}
\usepackage[numbers]{natbib}
\usepackage{hyperref}
\hypersetup{colorlinks=true,citecolor=blue,linkcolor=blue,urlcolor=blue}
\definecolor{linkblue}{RGB}{0,0,255}
\hypersetup{
  colorlinks=true,
  citecolor=blue,
  linkcolor=blue,
  urlcolor=blue
}

\newcommand{\doi}[1]{\href{shturl.cc/FBjQx7vl}{doi: #1}}
\newcommand{\ket}[1]{\left|#1\right\rangle}
\newcommand{\bra}[1]{\left\langle#1\right|}

\newcommand{\AOE}{\ensuremath{\mathrm{AOE}}}
\newcommand{\LA}{\ensuremath{\mathrm{LA}}}
\newcommand{\FC}{\ensuremath{\mathrm{FC}}}
\newcommand{\LF}{\ensuremath{\mathrm{LF}}}

\newcommand{\GHZ}{\ensuremath{\mathrm{GHZ}}}

\theoremstyle{plain}
\newtheorem{theorem}{Theorem}
\newtheorem{lemma}{Lemma}
\newtheorem{proposition}{Proposition}

\theoremstyle{definition}
\newtheorem{assumption}{Assumption}
\theoremstyle{remark}

\newtheorem*{remark*}{Remark}

\title{\bfseries Absoluteness of observed events in local friendliness:
a deterministic GHZ--Wigner's-friend no-go theorem}
\author{Yang Xiang\\[2pt]
\normalsize School of Physics and Electronics, Henan University, Kaifeng 475004, China\\[1pt]
\small \texttt{xiangyang@vip.henu.edu.cn}}
\date{}

\begin{document}
\maketitle

\vspace{-6pt}
\begin{center}
\begin{minipage}{0.95\textwidth}
\small
\noindent\textbf{Abstract.}\quad
The GHZ theorem gives the simplest deterministic contradiction between quantum
mechanics and local realism. We combine it with the extended Wigner's-friend
scenario: in each of three spacelike-separated laboratories, a friend performs a
quantum-nondemolition measurement of $\sigma_x$ on one particle of a
GHZ state and stores the outcome in a quantum memory; a superobserver either
reads that memory (setting $X$) or undoes the measurement and measures $\sigma_y$
(setting $Y$). Quantum mechanics fixes four perfect three-party correlations. We prove that
these correlations and the local-friendliness (LF) assumptions---absoluteness of
observed events ($\AOE$), local agency ($\LA$), and free choice ($\FC$)---yield
an algebraic contradiction. If quantum mechanics is correct and $\LA$ and $\FC$
are retained, $\AOE$ cannot hold. The argument is deterministic, uses no
inequality, and assigns no definite values to unperformed measurements.
We further show that single-site $\LA$ is insufficient: an eight-setting model
satisfies $\AOE$, $\FC$, and $\LA$ on every single site, reproduces the quantum
predictions for all eight settings, and yet violates $\LA$ for $V=\{B,C\}$. Thus
$\LA$ must be imposed on all subsets of distant sites, not only on individual
sites. In this three-party scenario the LF polytope equals the Bell-local
polytope; under the LF assumptions the operational statistics therefore admit a
Bell-local representation and satisfy the Mermin inequality, which a GHZ state
violates. Because all reported outcomes are superobservers' outcomes, a
three-party GHZ--Mermin experiment with reversible friends constitutes an LF
test: retaining $\LA$ and $\FC$, a violation excludes $\AOE$.
\vspace{5pt}

\end{minipage}
\end{center}

\vspace{4pt}

\section{Introduction}\label{sec:intro}

Quantum mechanics describes an isolated system by unitary evolution, preserving
superpositions, yet a measurement yields a single definite outcome. The theory does not
say which interactions count as measurements, nor why two different rules are needed at
all. Schr\"odinger's cat \cite{Schrodinger1935} and Wigner's friend \cite{Wigner1961} are
the two classic thought experiments that push this tension to the macroscopic level: in
Wigner's version a friend inside a sealed laboratory measures a quantum system and
obtains a definite result, while Wigner outside describes the whole laboratory (friend
included) as remaining in a superposition under unitary evolution. For an account of the
original Wigner's-friend scenarios, see Ref.~\cite{Lawrence2026}.

The modern, experimentally testable form of the idea is the \emph{extended Wigner's
friend scenario} (EWFS). Frauchiger and Renner \cite{FR2018} showed that a chain of four
agents reasoning about one another's observations leads to a contradiction under a small
set of assumptions. A different, Bell-like route was opened by Brukner
\cite{Brukner2018} and developed into the \emph{local friendliness} ($\LF$) no-go theorem
by Bong \emph{et al.}~\cite{Bong2020}: two spacelike-separated laboratories, each
containing a friend and a superobserver, cannot reproduce the quantum correlations if one
assumes (i) the \emph{absoluteness of observed events} ($\AOE$), (ii) \emph{local agency}
($\LA$, i.e.\ no influence of a spacelike-separated setting) and (iii) \emph{free choice}
($\FC$, i.e.\ no superdeterminism). In the bipartite scenario the theorem takes the form
of an inequality, whose violation is a statistical statement about many runs. It has been
extended to multipartite scenarios and to possibilistic arguments
\cite{HaddaraCavalcanti2023,HaddaraCavalcanti2025}.

Independently, the GHZ theorem \cite{GHZ1990} gives the cleanest deterministic
nonlocality argument, with no inequality and no statistical averaging: three
particles in a GHZ state satisfy a set of four perfect correlations that no
local hidden-variable model can reproduce. It is natural to ask
whether the same algebraic structure can be realized as a Wigner's-friend argument in the
$\LF$ framework. We show that it can. The resulting no-go theorem is deterministic,
uses exactly the three assumptions $\AOE$, $\LA$ and $\FC$, and assigns no
value to an unperformed measurement.

The protocol has three spacelike-separated laboratories. In each
laboratory a friend performs a quantum-nondemolition (QND) measurement
of \(\sigma_x\) on a spin and stores the outcome in a quantum memory. A
superobserver outside the laboratory later chooses between two settings:
reading the memory, which returns the friend's record, or undoing the
friend's interaction and measuring \(\sigma_y\) on the restored spin.
For the GHZ state, quantum mechanics fixes four perfect three-party
correlations: the product of the three friend records is \(+1\) when all
three memories are read, while the product of one friend record and the
two \(\sigma_y\) outcomes is \(-1\) when that site is read and the other
two are undone. However, within the LF framework---that is, under
\(\AOE\), \(\LA\), and \(\FC\)---these four correlations lead to an
algebraic contradiction.

The proof is short once the relevant distribution is identified. When all three
superobservers undo and measure, the three friend records and the
three \(\sigma_y\) outcomes all refer to events of the same run; the
records are later erased by the undo. The assumption \(\AOE\) assigns
a joint distribution to these six events. For each mixed setting with
one site read and two undone, the pair form of \(\LA\) equates,
conditional on the three friend records, the pair distribution of the
two \(\sigma_y\) outcomes with its marginal in that joint
distribution; and \(\FC\) equates the marginal on the three friend
records with the record distribution of the all-read setting. The four
relations then hold simultaneously under that joint distribution, and
their product is \(+1\) on the left and \(-1\) on the right. No value
is assigned to a measurement that was not performed.

The scenario is the canonical three-party \(\LF\) scenario with three
superobservers, three friends, two settings per superobserver and binary
outcomes. In their classification of canonical \(\LF\) scenarios,
Haddara and Cavalcanti \cite{HaddaraCavalcanti2025} show that for this
scenario the \(\LF\) polytope coincides with the Bell-local polytope and
construct a local hidden-variable model whose hidden variable is
distributed according to the joint distribution associated with the
all-non-query behaviour; this joint distribution is precisely our
all-\(Y\) distribution \(P_0\), the six-variable joint distribution of
the friends' records and the all-\(Y\) outcomes used in our proof. The
contribution of the present paper is not a new polytope result but an
explicit deterministic GHZ proof of the corresponding no-go statement:
the four correlations are multiplied inside one joint distribution whose
six variables all refer to events that occurred in a single run. We also
write down an explicit reversible recorder implementing the friends'
measurements and derive the associated Bell-local representation and the
Mermin inequality. A further addition is
Proposition~\ref{prop:singlela}: in the present three-party protocol the
single-site form of \(\LA\) is strictly weaker than the all-subset form,
and the eight-setting model constructed there reproduces the quantum
predictions for all eight settings while violating \(\LA\) for
\(V=\{B,C\}\).

Operationally, the same protocol is a three-party GHZ--Mermin
experiment in which every reported outcome is a superobserver outcome.
The \(X\) setting reads the friend's QND record, and the \(Y\) setting
undoes that record and measures \(\sigma_y\). The deterministic theorem
explains why such an experiment is an LF test; the Mermin inequality
gives its noise-robust operational form. A violation of the Mermin
inequality, with the all-subset form of \(\LA\) and \(\FC\) retained,
would therefore exclude \(\AOE\). This is not a reinterpretation of
existing GHZ--Mermin data: it adapts the measurement pattern by adding
the reversible friend layer.

The paper is organized as follows. Section~\ref{sec:ghz} recalls the GHZ state and proves
the contradiction lemma. Section~\ref{sec:model} constructs the protocol, its causal order
and the four quantum predictions. Section~\ref{sec:lf} states the three assumptions and
introduces the all-$Y$ distribution. Section~\ref{sec:theorem} proves the main theorem and
Proposition~\ref{prop:singlela}, and discusses unperformed measurements
and the role of the all-subset form of \(\LA\).
Section~\ref{sec:ineq} gives the Bell-local form and the Mermin inequality.
Section~\ref{sec:choice} discusses the status of the assumptions,
Section~\ref{sec:related} relates the argument to earlier work, and
Section~\ref{sec:conclusion} concludes. Appendix~\ref{app:mermin} derives
the bound \(S\le 2\) for the Mermin inequality of this protocol,
in which all outcomes are superobservers' outcomes.

\section{The GHZ state and the contradiction lemma}\label{sec:ghz}

\noindent\textbf{Notation.}
Throughout the paper, \(i\in\{A,B,C\}\) labels the three laboratories (and the spin in
laboratory \(i\)); \(F_i\) denotes the friend in laboratory \(i\), \(m_i\) her memory,
and \(S_i\) the superobserver outside it. The friend's \(\sigma_x\) record is
\(f_i\in\{+1,-1\}\). The setting chosen by \(S_i\) is \(s_i\in\{X,Y\}\), with setting
\(X\) reading the memory and setting \(Y\) undoing the friend's interaction and measuring
\(\sigma_y\). The outcome reported by \(S_i\) is \(a_i\in\{+1,-1\}\): \(a_i=f_i\) when
\(s_i=X\), and \(a_i=y_i\in\{+1,-1\}\), the \(\sigma_y\) outcome, when \(s_i=Y\). We write
\(\vec s=(s_A,s_B,s_C)\), \(\vec a=(a_A,a_B,a_C)\),
\(\vec f=(f_A,f_B,f_C)\), and \(\vec y=(y_A,y_B,y_C)\). For
\(V\subseteq\{A,B,C\}\), set \(\vec a_V=(a_i)_{i\in V}\) and
\(\vec y_V=(y_i)_{i\in V}\). The operational distribution of the superobservers' outcomes is
\(\wp(\vec a|\vec s)\), and \(P_{\vec s}(\vec a,\vec f)\) denotes,
for a given setting \(\vec s\), the joint distribution of the outcomes
and the friends' records supplied by \(\AOE\).

We begin with the state and the algebraic relation on which the argument rests.

Consider three spin-$\tfrac12$ particles in the GHZ state
\begin{equation}
\ket{\Psi_{\rm GHZ}}=\frac{1}{\sqrt2}\bigl(\ket{000}+\ket{111}\bigr),
\label{eq:ghz}
\end{equation}
where $\ket{0},\ket{1}$ are the $\sigma_z$ eigenstates with eigenvalues $+1,-1$. The
$x$- and $y$-basis states are
\begin{equation}
\ket{\pm}_x=\frac{\ket{0}\pm\ket{1}}{\sqrt2},\qquad
\ket{\pm}_y=\frac{\ket{0}\pm i\ket{1}}{\sqrt2}.
\label{eq:bases}
\end{equation}
Using $\ket{0}=(\ket{+}_x+\ket{-}_x)/\sqrt2$ and $\ket{1}=(\ket{+}_x-\ket{-}_x)/\sqrt2$,
the state in the $x$ basis is
\begin{equation}
\ket{\Psi_{\rm GHZ}}=\frac12\Bigl(
\ket{+++}_x+\ket{+--}_x+\ket{-+-}_x+\ket{--+}_x\Bigr).
\label{eq:ghzx}
\end{equation}
Every term in \eqref{eq:ghzx} contains an even number of minus signs, so
\begin{equation}
\langle \sigma_x^A\sigma_x^B\sigma_x^C\rangle=+1 .
\label{eq:xxx}
\end{equation}
A direct application of the Pauli algebra gives three complementary correlations,
\begin{equation}
\langle \sigma_x^A\sigma_y^B\sigma_y^C\rangle
=\langle \sigma_y^A\sigma_x^B\sigma_y^C\rangle
=\langle \sigma_y^A\sigma_y^B\sigma_x^C\rangle=-1 .
\label{eq:xyy}
\end{equation}
For the first of these, note that
$\sigma_x\ket{0}=\ket{1}$, $\sigma_x\ket{1}=\ket{0}$, $\sigma_y\ket{0}=i\ket{1}$ and
$\sigma_y\ket{1}=-i\ket{0}$, so
$\sigma_x^A\sigma_y^B\sigma_y^C\ket{000}=i^2\ket{111}=-\ket{111}$ and
$\sigma_x^A\sigma_y^B\sigma_y^C\ket{111}=(-i)^2\ket{000}=-\ket{000}$: the state
\eqref{eq:ghz} is an eigenstate with eigenvalue $-1$. The other two follow by permuting
the parties, since \eqref{eq:ghz} is symmetric.

Now suppose, for a moment, that in a single run all six observables $\sigma_x^i$ and
$\sigma_y^i$ have definite values
$f_A,f_B,f_C,y_A,y_B,y_C\in\{+1,-1\}$. Then \eqref{eq:xxx} and \eqref{eq:xyy} become the
four relations
\begin{equation}
\left\{
\begin{aligned}
&f_Af_Bf_C=+1,\qquad f_A\,y_B\,y_C=-1,\\
&y_A\,f_B\,y_C=-1,\qquad y_A\,y_B\,f_C=-1.
\end{aligned}
\right.
\label{eq:ghz4}
\end{equation}
Multiplying the last three relations gives
\begin{equation}
(f_Ay_By_C)(y_Af_By_C)(y_Ay_Bf_C)
=f_Af_Bf_C\,y_A^2y_B^2y_C^2=f_Af_Bf_C=-1,
\label{eq:mult}
\end{equation}
which contradicts the first. This is the GHZ contradiction.

\begin{lemma}[GHZ contradiction]\label{lem:contradiction}
There are no six numbers $f_A,f_B,f_C,y_A,y_B,y_C\in\{+1,-1\}$ that satisfy
\eqref{eq:ghz4}.
\end{lemma}

In the original GHZ argument the six values are treated as pre-existing properties of
the particles, i.e.\ as local realism. In an actual experiment each site measures only
one of the two observables $\sigma_x,\sigma_y$ in a given run, and the two do not commute.
The GHZ theorem is therefore counterfactual: it combines values that are never jointly
measured. The Wigner's-friend construction below replaces that counterfactual element
with a statement about events that are actually performed: $\AOE$ for each setting,
$\LA$ and $\FC$ across settings.

\section{A Wigner's-friend version of GHZ}\label{sec:model}

\subsection{The two perspectives of a sealed laboratory}\label{sec:perspectives}

As in the original Wigner's-friend thought experiment \cite{Wigner1961} and in the
extended Wigner's-friend scenario of Frauchiger and Renner \cite{FR2018}, the protocol
rests on a double description of one and the same measurement. Each laboratory
\(i\in\{A,B,C\}\) is assumed to be perfectly isolated from its environment, so that the
superobserver \(S_i\) outside can treat the whole laboratory (spin, friend and
memory) as a closed quantum system. Under the universal validity of quantum theory (the
quantum-universality premise of Ref.~\cite{FR2018}), the friend's measurement is described
from outside as a unitary evolution rather than as a collapse.

The two agents therefore give different accounts of the same event. \emph{Inside} the
laboratory, the friend performs an ordinary quantum measurement of \(\sigma_x\) on her spin
and obtains a single definite outcome, \(+1\) or \(-1\), which she records in her memory
\(m_i\); for her the measurement is a genuine event with one result. \emph{Outside} the
laboratory, the superobserver \(S_i\) applies no collapse to the sealed laboratory. If
the spin is initially in a superposition with \(|\alpha|^2+|\beta|^2=1\), the friend's
interaction copies it into the memory and leaves the laboratory in an entangled
superposition of the two record branches,
\begin{equation}
\bigl(\alpha\ket{+}_x+\beta\ket{-}_x\bigr)\ket{0}_{m_i}
\;\longrightarrow\;
\alpha\ket{+}_x\ket{0}_{m_i}
+\beta\ket{-}_x\ket{1}_{m_i},
\label{eq:dualview}
\end{equation}
where \(\ket{0}_{m_i}\) and \(\ket{1}_{m_i}\) carry the records \(+1\) and \(-1\),
respectively. The explicit unitary realizing this copy is the gate \(U_F\) in
\eqref{eq:uf} below. The two descriptions are both consistent with quantum mechanics; they
differ only in whether the recorded outcome is a definite,
observer-independent fact, or merely one branch of a coherent
superposition.

This is precisely the point at which the Wigner's-friend scenario goes beyond ordinary
measurement theory: it asks whether the friend's outcome is an absolute event,
independent of the superobserver's later action. The local-friendliness analysis of
Sections~\ref{sec:lf}--\ref{sec:theorem} turns this question into a contradiction under
\(\AOE\), \(\LA\) and \(\FC\). Because the external description is unitary, the
superobserver can in principle either read the friend's record or coherently reverse the
measurement and measure the spin anew. The next subsections make the recorder and the
operations explicit.

\subsection{Friends as reversible recorders}\label{sec:recorder}

\begin{figure}[t]
\centering
\begin{tikzpicture}[font=\small,>={Stealth[length=2mm]},scale=1.08,every node/.style={transform shape}]
  \tikzset{
    person/.pic={
      \draw[thick] (0,0.17) circle (0.15);
      \draw[thick] (0,0.02) -- (0,-0.36);
      \draw[thick] (-0.23,-0.10) -- (0.23,-0.10);
      \draw[thick] (0,-0.36) -- (-0.18,-0.68);
      \draw[thick] (0,-0.36) -- (0.18,-0.68);
    },
    spin/.pic={
      \draw[->,thick,red!70!black] (-0.16,0) -- (0.20,0);
      \fill[red!70!black] (0,0) circle (1.25pt);
    }
  }
  \node[draw,circle,fill=orange!20,inner sep=1pt,minimum size=1.25cm,align=center] (src) at (0,0) {GHZ\\source};
  \node[draw,dashed,rounded corners,fill=gray!8,minimum width=3.55cm,minimum height=1.58cm,align=center] (labA) at (0,3.18) {\tikz[baseline=-0.55ex]{\pic at (0,0) {spin};}~spin $A$, friend $F_A$\\[1pt] \footnotesize QND measure $\sigma_x$\\[1pt] memory $m_A$};
  \node[draw,dashed,rounded corners,fill=gray!8,minimum width=3.55cm,minimum height=1.58cm,align=center] (labB) at (-3.0,-1.62) {\tikz[baseline=-0.55ex]{\pic at (0,0) {spin};}~spin $B$, friend $F_B$\\[1pt] \footnotesize QND measure $\sigma_x$\\[1pt] memory $m_B$};
  \node[draw,dashed,rounded corners,fill=gray!8,minimum width=3.55cm,minimum height=1.58cm,align=center] (labC) at (3.0,-1.62) {\tikz[baseline=-0.55ex]{\pic at (0,0) {spin};}~spin $C$, friend $F_C$\\[1pt] \footnotesize QND measure $\sigma_x$\\[1pt] memory $m_C$};
  \draw[->] (src) -- (labA);
  \draw[->] (src) -- (labB);
  \draw[->] (src) -- (labC);
  \pic at (0,5.25) {person};
  \node[anchor=west] at (0.30,5.32) {$S_A$};
  \node[anchor=west,font=\footnotesize] at (0.30,4.98) {$X$ or $Y$};
  \draw[->] (0,4.55) -- (0,4.02);
  \pic at (-5.02,-2.82) {person};
  \node[anchor=east] at (-5.32,-2.58) {$S_B$};
  \node[anchor=east,font=\footnotesize] at (-5.32,-2.99) {$X$ or $Y$};
  \draw[->] (-4.66,-2.54) -- (-4.24,-2.26);
  \pic at (5.02,-2.82) {person};
  \node[anchor=west] at (5.32,-2.58) {$S_C$};
  \node[anchor=west,font=\footnotesize] at (5.32,-2.99) {$X$ or $Y$};
  \draw[->] (4.66,-2.54) -- (4.24,-2.26);
\end{tikzpicture}
\caption{The three-laboratory setup. A GHZ source sends one spin to each of three
spacelike-separated laboratories (dashed boxes). In each laboratory a friend performs a
QND measurement of $\sigma_x$ and stores the outcome in a memory $m_i$. The
superobserver $S_i$ outside has two settings, $X$ or $Y$: setting $X$ reads the memory,
obtaining $f_i$; setting $Y$ undoes the friend's interaction and measures $\sigma_y$ on the
restored spin, obtaining $y_i$.}
\label{fig:setup}
\end{figure}
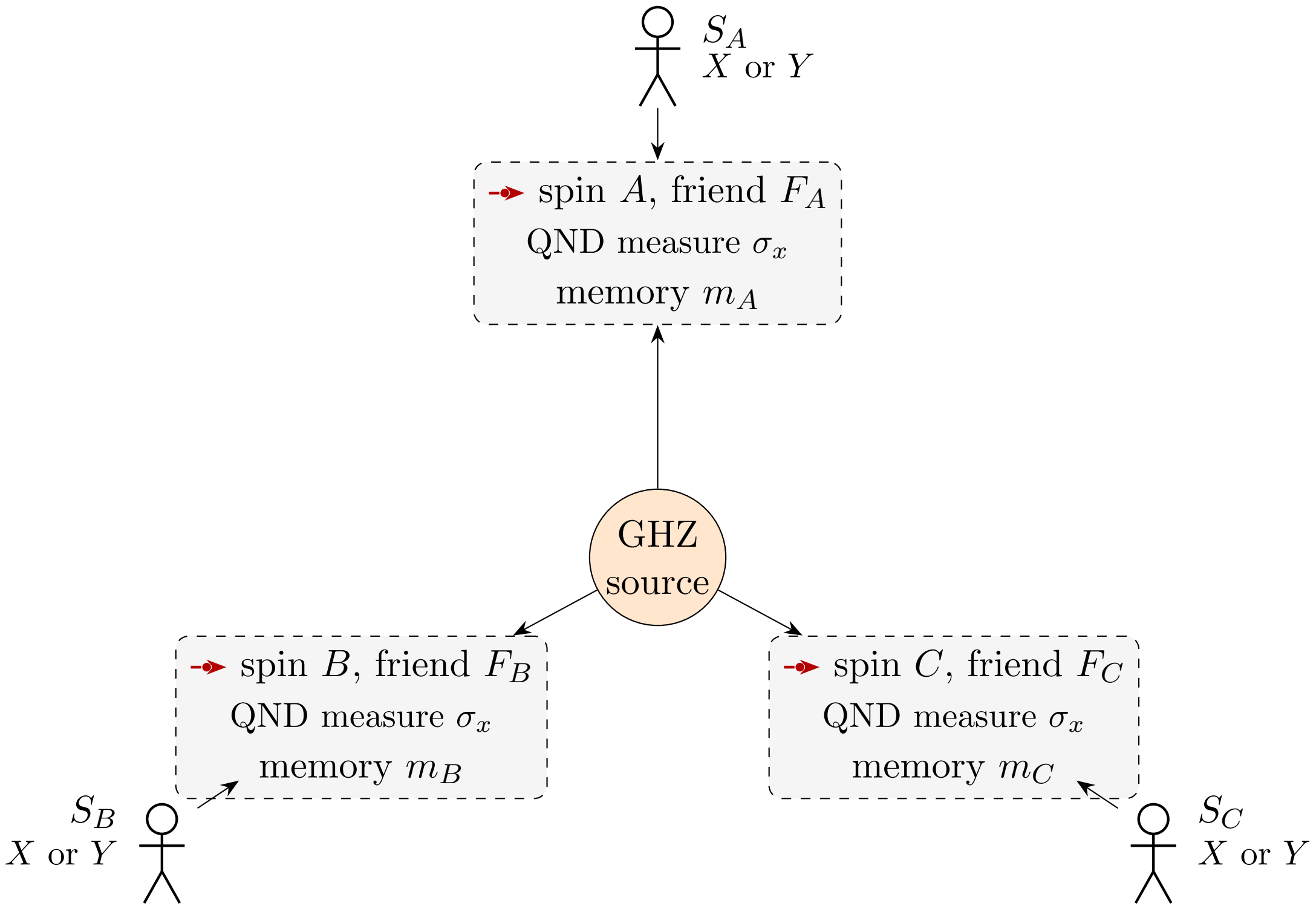

Three particles in the state \eqref{eq:ghz} are sent to three spacelike-separated
laboratories $A,B,C$ (Fig.~\ref{fig:setup}). In each laboratory the friend performs a
QND measurement of \(\sigma_x\): the measurement
copies the outcome into the memory \(m_i\) while preserving the eigenstates of
\(\sigma_x\). The memory is initially in the blank state $\ket{0}_{m_i}$, and the spin
is coupled to it by the controlled operation
\begin{equation}
U_F^{\,i}=\ket{+}_x\!\bra{+}_x^{\,i}\otimes I_{m_i}
+\ket{-}_x\!\bra{-}_x^{\,i}\otimes \sigma_x^{m_i},
\label{eq:uf}
\end{equation}
where $\sigma_x^{m_i}$ is the bit flip on the memory. This is a controlled bit-flip
(CNOT-type) gate:
\begin{equation}
U_F\ket{+}_x\ket{0}_m=\ket{+}_x\ket{0}_m,\qquad
U_F\ket{-}_x\ket{0}_m=\ket{-}_x\ket{1}_m .
\label{eq:ufaction}
\end{equation}
Thus the memory state $\ket{0}_m$ ($\sigma_z^m=+1$) records ``$+1$'' and $\ket{1}_m$
($\sigma_z^m=-1$) records ``$-1$''. The operation is QND with respect to $\sigma_x$,
because it is diagonal in the $\sigma_x$ basis of the spin:
\begin{equation}
[U_F,\sigma_x\otimes I_m]=0 ,
\label{eq:qnd}
\end{equation}
so the measured $\sigma_x$ eigenstate of the spin is preserved. It is also reversible:
since the $\ket{\pm}_x\bra{\pm}_x$ are orthogonal projectors summing to the identity
and $\sigma_x^{m_i}$ is Hermitian with $(\sigma_x^{m_i})^2=I_{m_i}$, \eqref{eq:uf} gives
\[
(U_F^{\,i})^\dagger=U_F^{\,i},\qquad (U_F^{\,i})^2=I .
\]

After all three friends have acted, using \eqref{eq:ufaction} term by term, the joint state is
\begin{equation}
\begin{aligned}
\ket{\Phi}={}&U_F^A U_F^B U_F^C\bigl(\ket{\Psi_{\rm GHZ}}\ket{000}_{m}\bigr)\\
={}&\frac12\Bigl(
\ket{+++}_s\ket{000}_m
+\ket{+--}_s\ket{011}_m+\ket{-+-}_s\ket{101}_m
+\ket{--+}_s\ket{110}_m\Bigr),
\end{aligned}
\label{eq:fourbranch}
\end{equation}
subscripts $s$ and $m$ denoting the three spins and the three memories.
Each record is perfectly correlated with the corresponding $\sigma_x$ outcome. The
four branches remain coherent, because the QND coupling is reversible.
The friend can be regarded as a reversible measurement device with a
quantum memory, not as a conscious observer.

\subsection{The two settings of each superobserver}\label{sec:settings}

Each superobserver $S_i$ has two settings.

\begin{description}
\item[Setting $X$ (read).] Measure the memory in its $\sigma_z$ basis. By
\eqref{eq:fourbranch} this returns the friend's $\sigma_x$ outcome with certainty; denote
it $f_i\in\{+1,-1\}$.
\item[Setting $Y$ (undo and measure).] Apply $U_F^\dagger=U_F$, which erases the record
and restores the spin to its pre-measurement state, and then measure
$\sigma_y$ on the spin; denote the result $y_i\in\{+1,-1\}$.
\end{description}

The friend's $\sigma_x$ measurement is performed in every run; the superobserver's choice
only determines whether the record is read or coherently undone and replaced by a
$\sigma_y$ measurement. Since $U_F^i$ acts only on spin $i$ and memory $m_i$ and the three
gates commute, any subset of superobservers can undo their friends' measurements
independently; the entanglement of the GHZ state does not obstruct a local unitary
operation. A read by one superobserver projects only that laboratory's subsystem and does
not affect the undo in the others.

All eight setting triples $\vec s=(s_A,s_B,s_C)\in\{X,Y\}^3$ are part of the experiment.
Table~\ref{tab:settings} lists, for each of them, the superobserver outcomes and the
distinct quantities entering the joint distribution of an \AOE\ description
(\S\ref{sec:lf}). The four triples with three $X$'s or one $X$ are the GHZ-type settings; these
are the settings in which perfect correlations are predicted (Sec.~\ref{sec:quantum}). In the
all-$Y$ setting all six outcomes occur in the same run, the three friend records being
later erased. The proof of Theorem~\ref{thm:main} uses the all-$Y$ setting and the four
GHZ-type settings; the remaining three settings are included to display the full protocol.

\begin{table}[t]
\centering
\small
\begin{tabular}{@{}cccc@{}}
\toprule
setting $(s_A,s_B,s_C)$ & superobserver outcomes $(a_A,a_B,a_C)$ &
distinct quantities in $P_{\vec s}$ & \#\\
\midrule
$(X,X,X)$ & $(f_A,f_B,f_C)$ & $f_A,f_B,f_C$ & 3\\
$(X,Y,Y)$ & $(f_A,y_B,y_C)$ & $f_A,f_B,f_C,y_B,y_C$ & 5\\
$(Y,X,Y)$ & $(y_A,f_B,y_C)$ & $f_A,f_B,f_C,y_A,y_C$ & 5\\
$(Y,Y,X)$ & $(y_A,y_B,f_C)$ & $f_A,f_B,f_C,y_A,y_B$ & 5\\
\midrule
$(Y,X,X)$ & $(y_A,f_B,f_C)$ & $f_A,f_B,f_C,y_A$ & 4\\
$(X,Y,X)$ & $(f_A,y_B,f_C)$ & $f_A,f_B,f_C,y_B$ & 4\\
$(X,X,Y)$ & $(f_A,f_B,y_C)$ & $f_A,f_B,f_C,y_C$ & 4\\
$(Y,Y,Y)$ & $(y_A,y_B,y_C)$ & $f_A,f_B,f_C,y_A,y_B,y_C$ & 6\\
\bottomrule
\end{tabular}
\caption{All eight settings of the protocol. The friends' records $f_A,f_B,f_C$ are
present in every run; at a site with setting $X$ the superobserver's outcome $a_i$ equals
$f_i$, while at a site with setting $Y$ it is $y_i$. The third column lists the distinct
quantities of the joint distribution $P_{\vec s}(\vec a,\vec f)$ implied by $\AOE$. The
all-$Y$ row is the only one containing all six outcomes.}
\label{tab:settings}
\end{table}

\subsection{Causal order}\label{sec:causal}

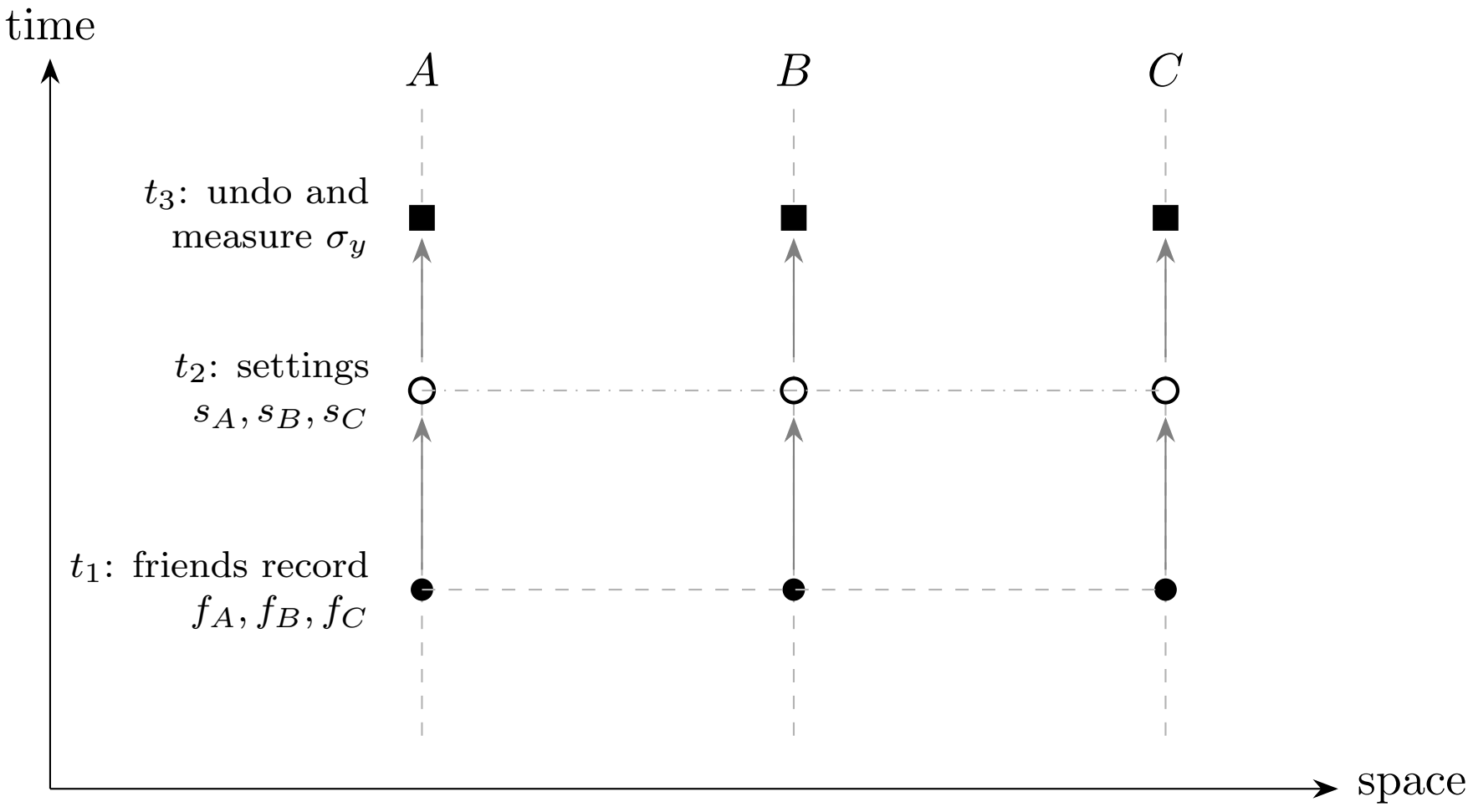
\begin{figure}[t]
\centering
\begin{tikzpicture}[font=\footnotesize,>={Stealth[length=2mm]},scale=1.05,every node/.style={transform shape}]
  \draw[->] (1.2,0.7) -- (10.9,0.7) node[right] {space};
  \draw[->] (1.2,0.7) -- (1.2,6.2) node[above] {time};
  \foreach \x/\nm in {4.0/A,6.8/B,9.6/C}{
    \draw[gray!60,dashed] (\x,1.1) -- (\x,5.85);
    \node[above,black] at (\x,5.85) {$\nm$};
  }
  \foreach \x in {4.0,6.8,9.6}{\fill (\x,2.2) circle (2.4pt);}
  \draw[gray!60,dashed] (4.0,2.2) -- (9.6,2.2);
  \node[left,font=\scriptsize,align=right] at (3.75,2.2) {$t_1$: friends record\\ $f_A,f_B,f_C$};
  \foreach \x in {4.0,6.8,9.6}{\draw[thick,fill=white] (\x,3.7) circle (2.6pt);}
  \draw[gray!60,dash dot] (4.0,3.7) -- (9.6,3.7);
  \node[left,font=\scriptsize,align=right] at (3.75,3.7) {$t_2$: settings\\ $s_A,s_B,s_C$};
  \foreach \x in {4.0,6.8,9.6}{
    \draw[fill=black] ($(\x,5.0)+(-0.09,-0.09)$) rectangle ($(\x,5.0)+(0.09,0.09)$);
  }
  \node[left,font=\scriptsize,align=right] at (3.75,5.0) {$t_3$: undo and\\ measure $\sigma_y$};
  \foreach \x in {4.0,6.8,9.6}{\draw[->,gray] (\x,2.35) -- (\x,3.5);}
  \foreach \x in {4.0,6.8,9.6}{\draw[->,gray] (\x,3.95) -- (\x,4.85);}
\end{tikzpicture}
\caption{Causal order in one run. The friends measure at $t_1$; the settings are chosen at
$t_2$, after the records exist at the same site but spacelike to one another; the
$Y$-operations act at $t_3$. The dashed line at $t_1$ marks that the three records are
spacelike separated, and the dash-dotted line at $t_2$ that the three choices are.
Nothing in the protocol forbids a setting from depending on the record made in
its own past light cone, which is why we state $\FC$ below as the assumption
that this freedom is not exploited.}
\label{fig:causal}
\end{figure}

Figure~\ref{fig:causal} shows the order of events in one run. At each site the friend
measures first, at $t_1$; the setting is chosen later, at $t_2$; the $Y$-operation is
performed later still, at $t_3$.

First, the three laboratories are spacelike separated at all three times, so no
influence can propagate between them. Second, the setting $s_i$ at a given site is chosen
\emph{after} the friend at that site has recorded $f_i$, so $s_i$ lies in the future light
cone of $f_i$. A setting may therefore depend on the local record without any violation
of relativistic causality. The assumption $\FC$ below says that, in fact, it does not:
the settings are statistically independent of the complete state of the run, which
includes the three records. This is the only place where the assumption has nontrivial content; it excludes
superdeterministic correlations between the settings and the records, the issue discussed
in \S\ref{sec:choice}.

\subsection{The four quantum predictions}\label{sec:quantum}

Because the QND copy preserves the $\sigma_x$ eigenstates and the undo restores them, and
because reading the memory returns the $\sigma_x$ outcome by \eqref{eq:fourbranch}, the
four GHZ-type settings reproduce the four GHZ correlations. In the all-$X$ configuration the
three memories are read. Reading the memories of \eqref{eq:fourbranch} in the $\sigma_z$ basis returns,
with probability $\tfrac14$ each, one of the four spin branches of
\eqref{eq:ghzx}; in each branch the product of the recorded signs is $+1$, in
agreement with \eqref{eq:xxx}:
\[
f_A f_B f_C=+1 . \qquad \textup{(Q1)}
\]
In the $(X,Y,Y)$ configuration \(S_A\) reads her memory while \(S_B\) and \(S_C\) undo
and measure \(\sigma_y\); the corresponding observable is $\sigma_x^A\sigma_y^B\sigma_y^C$, whose
eigenvalue is $-1$ by \eqref{eq:xyy}:
\[
f_A\, y_B\, y_C=-1 . \qquad \textup{(Q2)}
\]
By permutation symmetry,
\[
y_A\, f_B\, y_C=-1 , \qquad \textup{(Q3)}
\]
\[
y_A\, y_B\, f_C=-1 . \qquad \textup{(Q4)}
\]
All four relations are \emph{deterministic}: they hold in every ideal run, not merely on
average.

For completeness let us verify (Q2) from the state \eqref{eq:fourbranch}. In the
setting $(X,Y,Y)$ the superobservers $S_B$ and $S_C$ apply $U_F^\dagger$, which maps
$\ket{-}\ket{1}\mapsto\ket{-}\ket{0}$; the memory $m_A$ is read. The resulting state is
\begin{equation}
\ket{\Phi'}=\frac12\Bigl[\bigl(\ket{+++}+\ket{+--}\bigr)_{s}\ket{0}_{m_A}
+\bigl(\ket{-+-}+\ket{--+}\bigr)_{s}\ket{1}_{m_A}\Bigr]\ket{00}_{m_Bm_C}.
\label{eq:phiprime}
\end{equation}
The memory $m_A$ is correlated with the spin in laboratory \(A\), and
$\ket{+++}+\ket{+--}=\ket{+}_A\bigl(\ket{++}+\ket{--}\bigr)_{BC}$,
while $\ket{-+-}+\ket{--+}=\ket{-}_A\bigl(\ket{+-}+\ket{-+}\bigr)_{BC}$. So conditioning on
$f_A=+1$ leaves the spins at laboratories \(B\) and \(C\) in
$\ket{++}+\ket{--}\propto\ket{00}+\ket{11}$, on which
$\sigma_y\otimes\sigma_y=-1$; conditioning on $f_A=-1$ leaves
$\ket{-+}+\ket{+-}\propto\ket{00}-\ket{11}$, on which $\sigma_y\otimes\sigma_y=+1$.
In both cases $f_Ay_By_C=-1$, which is (Q2). Each $y$ is fair: the conditional
two-spin state is $\ket{00}\pm\ket{11}$, whose one-spin reduced state is $I/2$,
so $\sigma_y$ has zero expectation and $\pm1$ occur with equal probability.
(Q3) and (Q4) follow by permutation.

In the all-$Y$ setting all six outcomes $f_A,f_B,f_C,y_A,y_B,y_C$ occur in the same run
(the three records are later erased). No deterministic triple correlation holds
there: for the GHZ state the correlator $\langle \sigma_y^A\sigma_y^B\sigma_y^C\rangle$
vanishes. Nevertheless, this is the setting that supplies the joint distribution used in the
proof.

\section{The local-friendliness assumptions}\label{sec:lf}

The notation is that fixed at the beginning of Sec.~\ref{sec:ghz}.
We use the assumptions of Ref.~\cite{Bong2020}, adapted to three laboratories.
Ref.~\cite{HaddaraCavalcanti2025} states the same assumptions for an arbitrary number of
parties (it combines \(\LA\) and \(\FC\) in a single local-agency principle; we keep them
separate following Ref.~\cite{Bong2020}). The only feature specific to the
three-party case is that $\LA$ is imposed on joint probabilities at several sites, not
only on single outcomes.

\subsection{The assumptions}

\begin{assumption}[$\AOE$, Absoluteness of Observed Events]\label{ass:aoe}
Every event that occurs is a single real event, not relative to anything or anyone.
Formally, in the present experiment: for every setting $\vec s$ there is a joint
probability distribution $P_{\vec s}(\vec a,\vec f)$ over the three superobserver outcomes
and the three friends' records such that
\begin{equation}
\wp(\vec a|\vec s)=\sum_{\vec f}P_{\vec s}(\vec a,\vec f)
\quad\text{for all }\vec a,\vec s,
\label{eq:aoe1}
\end{equation}
and such that reading a record returns it:
\begin{equation}
P_{\vec s}(a_i\ne f_i)=0\qquad\text{whenever}\quad s_i=X .
\label{eq:aoe2}
\end{equation}
\end{assumption}

Equation~\eqref{eq:aoe1} is the standard probabilistic expression of $\AOE$ introduced in
Ref.~\cite{Bong2020}: the events that occur in a run have a joint distribution, and the
operational statistics is its marginal over the friends' records. In a setting with \(s_i=X\)
the variables \(a_i\) and \(f_i\) are the
same outcome; in a setting with \(s_i=Y\) they are two different events
that occur in the run---the friend's record and the superobserver's
\(\sigma_y\) outcome---and the joint distribution includes both of
them. \(\AOE\) makes no claim about measurements that were not performed.

\begin{assumption}[$\FC$, Free choice / no superdeterminism]\label{ass:fc}
The settings are freely chosen and statistically independent of the friends' records:
\begin{equation}
P_{\vec s}(\vec f)=P(\vec f)\qquad\text{for all }\vec s .
\label{eq:fc}
\end{equation}
\end{assumption}

\begin{assumption}[$\LA$, Local agency / locality]\label{ass:la}
The only events correlated with an intervention are in its future light cone. In the
present configuration of three spacelike-separated laboratories this means: for every
subset $V\subseteq\{A,B,C\}$ and any two setting triples $\vec s,\vec s'$ that agree on
$V$,
\begin{equation}
P_{\vec s}(\vec a_V|\vec f)=P_{\vec s'}(\vec a_V|\vec f)
\label{eq:la}
\end{equation}
for all outcomes and records of nonzero probability. In words, conditioning on
the friends' records, the joint probability of the
outcomes at any set $V$ of sites depends only on the settings at those sites, not
on settings chosen at spacelike-separated laboratories.
\end{assumption}

\subsection{Local agency on joint events}\label{sec:joint-la}

Equation~\eqref{eq:la} is a statement about every collection $V$ of superobserver
outcomes, not only about one site at a time. The setting $s_A$ is chosen at $t_2$ in
laboratory $A$, spacelike separated from the outcome events at laboratories \(B\) and
\(C\), and conditioning on $\vec f$ fixes the past at all three sites. An intervention by
\(S_A\) can therefore change neither the probability of a single event at laboratory
\(B\) nor the joint probability of specified outcomes at laboratories \(B\) and \(C\).
Applying this to an arbitrary subset $V$ gives \eqref{eq:la}.

Two logically distinct statements are involved. $\AOE$ supplies the joint
distribution $P_{\vec s}(\vec a,\vec f)$; marginalizing over the sites outside
$V$ gives a joint distribution of $\vec a_V$ and $\vec f$. Equation~\eqref{eq:la}
adds invariance: given $\vec f$, the conditional law of $\vec a_V$ does not
depend on settings at sites outside $V$. This is the multipartite locality
condition used in Ref.~\cite{HaddaraCavalcanti2025}. Existence is supplied by
$\AOE$ and invariance by $\LA$; neither restates the other.

The single-site instances of \eqref{eq:la} follow from instances on
larger subsets by summing over the outcomes at the additional sites:
for instance, summing the \(V=\{B,C\}\) instance over \(a_C\) gives the
\(V=\{B\}\) instance.
The converse does not hold. A family of distributions can have every single-site
conditional distribution invariant and still fail invariance for joint events;
Proposition~\ref{prop:singlela} proves that the converse fails already in the
present three-party protocol; its eight-setting model reproduces the quantum
predictions for all eight settings. In a multipartite experiment the coincidence
of specified outcomes at laboratories \(B\) and \(C\) is itself an event, so a
principle that constrains single events but not coincidences is not a locality
principle for the experiment. Accordingly, we take \eqref{eq:la} as the multipartite locality
condition for this experiment: it constrains such joint events.
Allowing an intervention by \(S_A\) to alter the conditional probability
of a coincidence at laboratories \(B\) and \(C\) would be the nonlocal
alternative to \(\LA\).

\subsection{The all-\texorpdfstring{$Y$}{Y} distribution}

We reserve the symbol
\begin{equation}
P_0(f_A,f_B,f_C,y_A,y_B,y_C):=P_{(Y,Y,Y)}(f_A,f_B,f_C,a_A,a_B,a_C)
\label{eq:p0}
\end{equation}
for the \AOE\ distribution of the setting $(Y,Y,Y)$, in which $a_i=y_i$ for all $i$.
This is a probability distribution over six binary variables. All six are events that occur in this
setting: the friends record $f_A,f_B,f_C$ at $t_1$, and the superobservers undo the
friends' interactions and measure $y_A,y_B,y_C$ at $t_3$. Nothing in $P_0$ is
counterfactual; every variable refers to an event of that run.

Nor is $P_0$ read off from the final statistics of the all-$Y$ run. After the undo only
the three $y$ outcomes remain readable; the three records are gone. $P_0$ is the joint
distribution that $\AOE$ assigns to the six events that occurred in that run.
After the undo only the three $y$ outcomes remain readable, so the marginal of
$P_0$ on $\vec f$ does not appear in the final statistics of the all-$Y$ run.
By $\FC$, this marginal equals that of the all-read setting, which the quantum
prediction (Q1) localizes on $f_Af_Bf_C=+1$. The records are erased, yet they are among the facts of the run.

Three instances of \eqref{eq:la} will be used below. Taking $V=\{B,C\}$ and comparing
$\vec s=(X,Y,Y)$ with $\vec s'=(Y,Y,Y)$ gives
\begin{equation}
P_{XYY}(a_B,a_C|\vec f)=P_{YYY}(a_B,a_C|\vec f)
\;\Longleftrightarrow\;
P_{XYY}(y_B,y_C|\vec f)=P_0(y_B,y_C|\vec f),
\label{eq:lapair1}
\end{equation}
because $a_B=y_B$, $a_C=y_C$ in both settings. Similarly, with $V=\{A,C\}$ and
$V=\{A,B\}$,
\begin{equation}
P_{YXY}(y_A,y_C|\vec f)=P_0(y_A,y_C|\vec f),\qquad
P_{YYX}(y_A,y_B|\vec f)=P_0(y_A,y_B|\vec f).
\label{eq:lapair2}
\end{equation}
These three equations link the all-$Y$ distribution to the three GHZ-type settings with one
$X$ and two $Y$'s.

\section{Main theorem}\label{sec:theorem}

The no-go theorem established below shows that the quantum predictions
(Q1)--(Q4), which are not assumptions but consequences of quantum theory
for this protocol, are incompatible with the joint assumption of
$\AOE$, $\LA$, and $\FC$.

\begin{theorem}\label{thm:main}
The predictions (Q1)--(Q4) are incompatible with $\AOE$, $\FC$ and
$\LA$: no family of distributions satisfying Assumptions~\ref{ass:aoe}--\ref{ass:la} can
reproduce all four relations.
\end{theorem}

\begin{proof}
Assume $\AOE$, $\FC$ and $\LA$, and let $P_0=P_{YYY}$ be the distribution
\eqref{eq:p0}.

\emph{Step 1 (the all-read relation holds under $P_0$).} In the setting $(X,X,X)$ we have
$a_i=f_i$ by \eqref{eq:aoe2}. The quantum prediction (Q1) says that
$f_Af_Bf_C=+1$ with probability one under $P_{XXX}$. By $\FC$, \eqref{eq:fc}, the
distribution of $\vec f$ is the same in $(X,X,X)$ and in $(Y,Y,Y)$; hence
\begin{equation}
P_0(f_Af_Bf_C=+1)=P_{XXX}(f_Af_Bf_C=+1)=1 .
\label{eq:step1}
\end{equation}

\emph{Step 2 (the $(X,Y,Y)$ relation holds under $P_0$).} In the setting $(X,Y,Y)$ we have
$a_A=f_A$, $a_B=y_B$ and $a_C=y_C$. We claim that the $(f_A,y_B,y_C)$-marginal of $P_0$
equals the $(f_A,y_B,y_C)$-distribution of $P_{XYY}$. Indeed, for any values $a,b,c$,
\begin{equation}
\begin{aligned}
&P_0(f_A=a,y_B=b,y_C=c)\\
&\quad=\sum_{f_B,f_C}P_0(f_A=a,f_B,f_C)\,
P_0(y_B=b,y_C=c\mid f_A=a,f_B,f_C)\\
&\quad=\sum_{f_B,f_C}P_{XYY}(f_A=a,f_B,f_C)\,
P_{XYY}(y_B=b,y_C=c\mid f_A=a,f_B,f_C)\\
&\quad=P_{XYY}(f_A=a,y_B=b,y_C=c).
\end{aligned}
\label{eq:step2}
\end{equation}
In the second equality we used $\FC$ to replace $P_0(\vec f)$ by
$P_{XYY}(\vec f)$, and
\eqref{eq:lapair1} to replace the conditional pair probability. By the quantum prediction
(Q2), $P_{XYY}(f_Ay_By_C=-1)=1$; therefore
\begin{equation}
P_0(f_Ay_By_C=-1)=1 .
\label{eq:step2b}
\end{equation}

\emph{Step 3 (the other two GHZ-type relations hold under $P_0$).} The same argument with
\eqref{eq:lapair2} gives, using (Q3) and (Q4),
\begin{equation}
P_0(y_Af_By_C=-1)=1,\qquad P_0(y_Ay_Bf_C=-1)=1 .
\label{eq:step3}
\end{equation}

\emph{Step 4 (multiply).} The four events expressed by \eqref{eq:step1},
\eqref{eq:step2b}, and the two relations in \eqref{eq:step3} each have
probability one under $P_0$; hence their intersection has probability one.
On this intersection,
\begin{equation}
(f_Af_Bf_C)(f_Ay_By_C)(y_Af_By_C)(y_Ay_Bf_C)
=f_A^2f_B^2f_C^2y_A^2y_B^2y_C^2=+1,
\end{equation}
whereas the product of the right-hand sides is
$(+1)(-1)(-1)(-1)=-1$. This is a contradiction.
\end{proof}

Each assumption enters at a distinct step. $\AOE$ supplies the existence of a joint
distribution $P_{\vec s}(\vec a,\vec f)$ and the rule $a_i=f_i$ at an $X$-site; $\FC$
identifies the distribution of $\vec f$ across settings; and the pair form of $\LA$
transports the pair marginals of $y$'s from the all-$Y$ setting to the three mixed GHZ-type
settings. None of the three is redundant.

\begin{remark*}[Unperformed measurements]
\label{rem:nojd}
The proof assigns no value to a measurement that was not performed. The only
six-outcome joint distribution that appears is $P_0$, corresponding to the setting
$(Y,Y,Y)$, in which all six outcomes occur (the three friend records are later erased by
the undo). In the settings $(X,Y,Y)$, $(Y,X,Y)$ and $(Y,Y,X)$ the proof uses only the
outcomes recorded there (the three records and the two $\sigma_y$ outcomes), together
with the conditional probabilities supplied by $\LA$. In particular, no value is
assigned to $y_A$ in a run whose setting is $(X,Y,Y)$. The records $f_B,f_C$ in that run
were recorded by the friends before the undo, and $\AOE$ states that these occurred
events are real. Peres's statement that unperformed experiments have no results
\cite{Peres1978} concerns experiments that were not performed; it is
consistent with the premises used here.
\end{remark*}

In a multipartite scenario, $\LA$ is a condition on joint events, not only on
single-site marginals. This is the form imposed in the multipartite \(\LF\) framework of
Ref.~\cite{HaddaraCavalcanti2025}. For two parties, the all-subset
condition reduces to the single-site condition. For three
parties, pair subsets such as \(V=\{B,C\}\) impose genuinely new
conditions. If one retains only the single-site marginals (which follow from
\eqref{eq:la} but do not imply it), the pair transport
\eqref{eq:lapair1}--\eqref{eq:lapair2} is unavailable.

\begin{proposition}[Single-site local agency is insufficient]\label{prop:singlela}
In the three-party protocol of Section~\ref{sec:model}, there exists an eight-setting
model that satisfies \(\AOE\), \(\FC\), and the single-site instances of \(\LA\)
(\(V=\{A\},\{B\},\{C\}\)), reproduces all eight setting distributions predicted by
quantum mechanics, but violates \(\LA\) for \(V=\{B,C\}\).
\end{proposition}

\begin{proof}
We construct the model explicitly. Let
\[
\mathcal F_+=\{(1,1,1),(1,-1,-1),(-1,1,-1),(-1,-1,1)\},
\]
and draw \(\vec f=(f_A,f_B,f_C)\) uniformly from \(\mathcal F_+\). The
same draw is used in every setting, so the marginal law of \(\vec f\)
is setting-independent; this is \(\FC\). At an \(X\)-site set
\(a_i=f_i\). At a \(Y\)-site, draw \(y_i\) according to the rules in the following
table:
\begin{center}
\begin{tabular}{@{}ccc@{}}
\toprule
setting & rule for the \(Y\)-outcomes & relation\\
\midrule
\((X,X,X)\) & none & \(f_Af_Bf_C=+1\)\\
\((X,Y,Y)\) & draw \(y_B=\pm1\) fairly, set \(y_C=-f_Ay_B\) &
\(f_Ay_By_C=-1\)\\
\((Y,X,Y)\) & draw \(y_A=\pm1\) fairly, set \(y_C=-f_By_A\) &
\(y_Af_By_C=-1\)\\
\((Y,Y,X)\) & draw \(y_A=\pm1\) fairly, set \(y_B=-f_Cy_A\) &
\(y_Ay_Bf_C=-1\)\\
\((Y,X,X)\) & draw \(y_A=\pm1\) fairly and independently & \\
\((X,Y,X)\) & draw \(y_B=\pm1\) fairly and independently & \\
\((X,X,Y)\) & draw \(y_C=\pm1\) fairly and independently & \\
\((Y,Y,Y)\) & draw \(y_A,y_B,y_C\) independently and fairly & \\
\bottomrule
\end{tabular}
\end{center}
At every \(X\)-site set \(a_i=f_i\), and at every \(Y\)-site set
\(a_i=y_i\). Each setting thus comes with a joint distribution of
\((\vec a,\vec f)\); the condition \(a_i=f_i\) at \(X\)-sites holds
with probability one. This is \(\AOE\).

For a single site \(i\), conditional on \(\vec f\), the outcome \(a_i\)
is either the fixed value \(f_i\) (if \(s_i=X\)) or a fair sign
(if \(s_i=Y\)). At a \(Y\)-site, the fairness is a statement about the
marginal of \(a_i\) given \(\vec f\): in \((X,Y,Y)\), for example,
both \(y_B\) and \(y_C=-f_Ay_B\) are fair conditional on \(\vec f\),
although they are correlated. Hence \(P_{\vec s}(a_i|\vec f)\)
depends only on \(s_i\), not on the remote settings. The single-site
instances of \eqref{eq:la} hold.

It remains to check the operational distributions. In the four
GHZ-type settings the rules give exactly the four perfect correlations
(Q1)--(Q4), with each allowed outcome triple occurring with probability
\(1/4\). In each of the other four settings---\((Y,X,X)\), \((X,Y,X)\),
\((X,X,Y)\), and \((Y,Y,Y)\)---the three outcome variables are
independent and unbiased, so the outcome triple is uniform on the
eight possibilities. In these four settings the three single means,
the three pair correlations, and the triple correlation therefore all
vanish. These are also the quantum distributions for the corresponding
three Pauli observables. Thus the model reproduces all quantum
distributions.

Finally, \eqref{eq:la} fails for \(V=\{B,C\}\) between
\((X,Y,Y)\) and \((Y,Y,Y)\). Given \(\vec f\), in \((X,Y,Y)\) one has
\(y_By_C=-f_A\) with probability one, whereas in \((Y,Y,Y)\) the
variables \(y_B\) and \(y_C\) are conditionally independent and fair,
so \(P(y_By_C=+1|\vec f)=1/2\). The conditional pair distributions are
therefore different, although the two settings agree on \(B\) and \(C\).
\end{proof}

Proposition~\ref{prop:singlela} shows that, in the present three-party
protocol, the single-site instances of \(\LA\) cannot yield a
contradiction with the quantum predictions: \(\AOE\), \(\FC\), and
single-site \(\LA\) are jointly compatible with the quantum predictions
for all eight settings. Hence, since these assumptions are jointly
compatible with quantum mechanics, any derivation of a contradiction
must add a premise that excludes this model (or the class of models to
which it belongs). The all-subset form \eqref{eq:la} supplies exactly
what is missing: it relates the pair marginals of \(P_0\) to the three
mixed GHZ-type settings, and leaves \(\AOE\) as the only LF assumption
that can fail. In this sense, the two forms of \(\LA\) are genuinely distinct in the
three-party protocol, whereas for two parties the all-subset condition
reduces to the single-site condition and the distinction is vacuous.

Theorem~\ref{thm:main} is a deterministic incompatibility statement,
not itself a statistical inequality. Its operational test is the Mermin inequality of
Sec.~\ref{sec:ineq}. Because the observed outcomes there are superobservers'
outcomes, a violation with \(\LA\) and \(\FC\) retained forces \(\AOE\) to fail.
The all-subset form of \(\LA\) is essential:
Proposition~\ref{prop:singlela} shows that the single-site form admits a
model that reproduces the quantum predictions for all eight settings.

\section{Bell-local form and Mermin inequality}\label{sec:ineq}

The \(\LF\) assumptions are logically weaker than local realism: local realism assigns
definite values to all observables, including those not measured, whereas \(\AOE\)
assigns values only to events that actually occur. Both frameworks share \(\LA\) and
\(\FC\). In the present three-party, two-setting, binary-outcome scenario, however, the
two sets of admissible operational statistics coincide: the \(\LF\) polytope equals the
Bell-local polytope~\cite{HaddaraCavalcanti2025}. Below we give an explicit proof for
this protocol.

The deterministic theorem concerns the logical structure of the
assumptions rather than a directly measured frequency distribution:
\(P_0\) is the joint distribution that \(\AOE\) assigns to the six
events of the all-\(Y\) run, but after the undo only the three \(y\)
outcomes remain readable. We now give the statistical (inequality)
version of the same protocol. Lemma~\ref{lem:lhv} below shows that,
under \(\AOE\), \(\LA\), and \(\FC\), the operational statistics admit a
local hidden-variable model whose hidden variable is the six-tuple
\(\lambda=(f_A,f_B,f_C,y_A,y_B,y_C)\) distributed according to \(P_0\).
This connects the deterministic argument to the \(\LF\)
literature and yields a directly testable inequality.

\begin{lemma}[Bell-local form]\label{lem:lhv}
Assume $\AOE$, $\FC$ and $\LA$, and let $P_0$ be the distribution \eqref{eq:p0}. For
every setting $\vec s$ and every outcome triple $\vec a$,
\begin{equation}
\wp(\vec a|\vec s)=\sum_{\lambda}P_0(\lambda)\prod_{i=A,B,C}
\delta\!\left(a_i,\lambda_i^{s_i}\right),
\label{eq:lhv}
\end{equation}
where $\lambda=(f_A,f_B,f_C,y_A,y_B,y_C)$ and
$\lambda_i^X=f_i$, $\lambda_i^Y=y_i$.
\end{lemma}

\begin{proof}
Fix $\vec s$ and let $V=\{i:s_i=Y\}$ be the set of sites whose superobserver chooses $Y$.
At the sites with $X$ we have $a_i=f_i$ with probability one by \eqref{eq:aoe2}. For the sites in
$V$, $\LA$ in the form \eqref{eq:la} with the setting $\vec s$ and the all-$Y$ setting
$\vec s'=(Y,Y,Y)$ gives $P_{\vec s}(\vec a_V|\vec f)=P_0(\vec a_V|\vec f)=P_0(\vec y_V|\vec f)$, since the two
settings agree on $V$ (both have $Y$ at those sites). Using $\FC$,
$P_{\vec s}(\vec f)=P_0(\vec f)$, we obtain
\begin{equation}
\begin{aligned}
\wp(\vec a|\vec s)
&=\sum_{\vec f}P_{\vec s}(\vec f)\,
\prod_{i\notin V}\delta(a_i,f_i)\,
P_{\vec s}(\vec a_V|\vec f)\\
&=\sum_{\vec f}P_0(\vec f)\,
\prod_{i\notin V}\delta(a_i,f_i)\,
P_0(\vec y_V|\vec f)\\
&=\sum_{\lambda}P_0(\lambda)\prod_{i=A,B,C}\delta(a_i,\lambda_i^{s_i}),
\end{aligned}
\end{equation}
which is \eqref{eq:lhv}.
\end{proof}

Thus the operational behaviour lies in the Bell-local polytope, and every Bell
inequality for the three-party, two-setting, two-outcome scenario holds. In particular,
the Mermin inequality \cite{Mermin1990}
\begin{equation}
S\equiv \langle f_Af_Bf_C\rangle-\langle f_Ay_By_C\rangle
-\langle y_Af_By_C\rangle-\langle y_Ay_Bf_C\rangle\le 2
\label{eq:mermin}
\end{equation}
holds under $\AOE+\LA+\FC$, where the averages are taken over the observed statistics of
the four GHZ-type settings. Quantum mechanics gives $S=1-(-1)-(-1)-(-1)=4$. For a GHZ source
with white-noise visibility $v$, i.e.\ the state $v\ket{\GHZ}\!\bra{\GHZ}+(1-v)I/8$, one
finds $S=4v$, so the violation requires $v>\tfrac12$. Appendix~\ref{app:mermin}
gives the derivation of the Mermin inequality \eqref{eq:mermin} of this protocol.

All outcomes entering $S$ are the superobservers' reported outcomes.
At an $X$-site the superobserver reads the friend's record;
at a $Y$-site she undoes the friend's QND interaction and measures $\sigma_y$.
Operationally this is the standard three-party GHZ--Mermin experiment, but the
friend layer is what makes it an LF test. A conventional GHZ--Mermin experiment
cannot be relabeled into an LF test: without the friend's QND record and the
readout/undo alternative, $\AOE$ is not among the premises. With the layer, and
using the all-subset $\LA$ of Eq.~\eqref{eq:la}, $S>2$ rules out
$\AOE+\LA+\FC$; if $\LA$ and $\FC$ are retained, it rules out $\AOE$.

Lemma~\ref{lem:lhv} is an explicit realization, for the present protocol, of the local
hidden-variable model that Ref.~\cite{HaddaraCavalcanti2025} proves exists in this
scenario. Since every Bell-local behaviour is
local-friendly, the lemma shows that for this scenario the \(\LF\) polytope
coincides with the Bell polytope, in agreement with the classification of canonical $\LF$
scenarios in Ref.~\cite{HaddaraCavalcanti2025}. Theorem~\ref{thm:main} extracts the
contradiction directly from the single joint distribution $P_0$, without using a Bell inequality.

\section{Status of the assumptions}\label{sec:choice}

\subsection{The three-way choice}

Theorem~\ref{thm:main} says that (Q1)--(Q4) cannot coexist with
$\AOE$, $\LA$ and $\FC$. Dropping any one removes the contradiction:
denying $\AOE$ gives up absoluteness of events, as in the
interpretations discussed in Sec.~\ref{sec:deny} that make outcomes
relative to an observer, an agent, or a branch; denying $\LA$ allows a distant setting to change
joint conditional probabilities, as in nonlocal hidden-variable
theories; denying $\FC$ allows settings correlated with the state of the
run, i.e.\ superdeterminism. A fourth option denies (Q1)--(Q4)
themselves, as discussed in \S\ref{sec:collapse}.

A concrete $\neg\LA$ theory is Bohmian mechanics \cite{Bohm1952}. It
reproduces the quantum predictions, assigns definite positions (hence
definite outcomes, as $\AOE$ requires), and allows settings independent
of the particle state ($\FC$); it is nonlocal by construction.
Theorem~\ref{thm:main} is therefore compatible with Bohmian mechanics
and constrains it: because the theory reproduces the quantum
predictions and satisfies \(\AOE\) and \(\FC\), it cannot satisfy all
instances of \(\LA\), so at least one instance
of \eqref{eq:la} must fail. After averaging over
$\vec f$, the theory reproduces no-signalling statistics, so the failure
must occur in the conditional laws: given $\vec f$, a later outcome can
depend on a remote setting. The theorem does not identify the failing
instance; if all single-site instances hold, some $V$ with $|V|\ge2$
must fail. Whether Bohmian mechanics violates a single-site or only a
joint instance is not decided here.

\(\LA\) and \(\FC\) have independent motivation. \(\LA\) gives
conditional no-signalling: given \(\vec f\), a local setting cannot
change conditional probabilities at spacelike-separated sites. \(\FC\)
makes the marginal law of \(\vec f\) setting-independent and states
that settings are freely chosen and independent of \(\vec f\), hence of
the pre-setting state. Combining the two and averaging over \(\vec f\)
must therefore yield operational no-signalling. If both and quantum
mechanics hold, \(\AOE\) is the only \(\LF\) assumption that can fail:
the events cannot all be absolute facts independent of any observer.

\subsection{Occurred events and unperformed measurements}\label{sec:observed}

Every run contains a recording by each friend. From outside, at $t_1$
the friend's measurement is the unitary $U_F$ correlating spin and
memory; after all three friends act, the state is \eqref{eq:fourbranch}
and the memories carry $f_i$. If $S_i$ chooses $X$, she reads
$a_i=f_i$; if $Y$, she applies $U_F^\dagger$, erasing the record, and
measures $\sigma_y$. The choice at $t_2$ determines what $S_i$ does,
not whether the record was made. ``Not read out'' is not ``not
performed''.

For every setting \(\vec s\), including settings in which some sites
choose \(Y\) and the corresponding memories are therefore not read,
\(\AOE\) supplies a joint distribution \(P_{\vec s}(\vec a,\vec f)\)
over the superobservers' reported outcomes and the three friends'
records. The readout condition \eqref{eq:aoe2} gives $a_i=f_i$ at an
$X$-site; at a $Y$-site, $a_i=y_i$ is a distinct event. This matches 
the bipartite \(\LF\) formulation of Ref.~\cite{Bong2020},
in which the joint distribution contains the friends' outcomes \(c,d\)
whether or not a laboratory is queried, while the query condition
requires the superobserver's outcome to agree with \(c\) or \(d\) only
when that laboratory is queried.
Thus $\AOE$ requires the friend's record to be a real event of the run;
no trace need survive to the end, as also noted in
Ref.~\cite{HaddaraCavalcanti2025}. Under $\AOE$, later erasure therefore
does not remove it from the events of the run: the record existed between
measurement and undo, and could have been reported then; disentangling
memory from spin does not alter that the earlier recording occurred. To
claim otherwise is to deny $\AOE$.

Therefore the standard counterfactual objection does not apply: no value
is assigned to unperformed measurements. Peres's statement that
unperformed experiments have no results \cite{Peres1978} is consistent
with the premises used here. Theorem~\ref{thm:main} is consistent with
this statement: in \((X,Y,Y)\), \(y_A\) is undefined and never assumed,
and the only six-variable distribution is \(P_0\) for the all-\(Y\)
setting. The theorem uses \(\AOE\), which treats each friend's
recording as an event in every run regardless of later readout.
Rejecting this assumption may take different forms; one is that a
reversible measurement produces no definite outcome until it is read or
decoherence occurs, which is the position taken in
Ref.~\cite{Zukowski2021} and discussed in Sec.~\ref{sec:related}.

\subsection{What denying \texorpdfstring{$\AOE$}{AOE} means}\label{sec:deny}

Denying \(\AOE\) is a substantial step: it gives up the claim that an outcome which is
definite for one observer is a single event independent of any observer. Several
interpretations take this route, though they describe the resulting relativity of facts
differently. In relational quantum mechanics, a fact is relative to the physical system
interacting with the observed system. In QBism, an outcome is a personal experience of
the agent who obtains it; it is real for that agent, but not an observer-independent
fact, and agreement with other agents is reached through communication. In the 
relative-state (Everettian) tradition and in many-worlds
readings, an outcome is definite only relative to a branch.

The theorem shows where this step becomes unavoidable in the protocol considered here. At
a site with setting \(Y\), the friend has recorded \(f_i\) and the superobserver later
obtains \(y_i\). When all three sites choose \(Y\), six events occur, although the
friends' records are later erased. Denying \(\AOE\) means that these events need not all be absolute
facts of one run. Which event fails, and what replaces absoluteness, is
left open: the theorem is a no-go statement, not a proposal for a replacement.

\subsection{Decoherence, collapse, and macroscopic friends}\label{sec:collapse}

If the friend's memory is coupled to an uncontrolled environment, the branches decohere
irreversibly, the undo can no longer restore the GHZ correlations, and (Q2)--(Q4) fail.
That is the fourth option: the predictions (Q1)--(Q4) themselves fail,
as in an objective-collapse model. Whether a coherent undo restores the
three-particle correlations is, in the end, an experimental question.
The unitary description predicts that it does; interference experiments
of the kind reported in Ref.~\cite{Bong2020} probe this coherent-undo
effect. If the friend is a genuinely macroscopic observer, one may doubt
that the unitary description of her laboratory is available in practice; that is a
question of experimental feasibility, not of the logic of the argument, and it is why the
experiments of Ref.~\cite{Bong2020} use photonic friends.

\section{Relation to earlier work}\label{sec:related}

\subsection{Local friendliness and multipartite Bell locality}

The local-friendliness theorem of Bong \emph{et al.}~\cite{Bong2020}
concerns two laboratories, each with a friend and a superobserver. Under
\(\AOE\), \(\LA\) and \(\FC\) the operational statistics obey the \(\LF\)
inequalities, whose quantum violation is statistical. The present
protocol is the three-party GHZ version: three laboratories, three
friends, two settings per superobserver, and binary outcomes. For some
bipartite \(\LF\) scenarios the \(\LF\) polytope can be strictly larger
than the Bell-local polytope; in the scenario considered here the two
polytopes coincide. This follows from the multipartite analysis of
Haddara and Cavalcanti \cite{HaddaraCavalcanti2025}. Lemma~\ref{lem:lhv}
gives an explicit instance of their local hidden-variable construction:
the hidden variable is the six-tuple
\(\lambda=(f_A,f_B,f_C,y_A,y_B,y_C)\) distributed according to \(P_0\),
the joint distribution of the friends' records and the all-\(Y\)
outcomes.
Theorem~\ref{thm:main} gives an elementary deterministic proof of the
resulting no-go statement for this GHZ scenario, consistent with the
general results of Ref.~\cite{HaddaraCavalcanti2025}. Independently of
this, Proposition~\ref{prop:singlela} addresses the form of \(\LA\)
itself: in this protocol the single-site form of \(\LA\) is strictly
weaker than the all-subset form. Earlier possibilistic
arguments \cite{HaddaraCavalcanti2023}, extensions to
Kochen--Specker noncontextuality \cite{Walleghem2025NC}, time-ordered
analogues \cite{Mukherjee2026Causal}, and a contextuality-inspired
variant of the \(\LF\) theorem \cite{Walleghem2025Ctx} pursue related
questions in neighbouring frameworks.

\subsection{GHZ, Wigner's friend, and Frauchiger--Renner}

Brukner's 2018 paper also contains a deterministic three-party GHZ version in its
appendix \cite{Brukner2018}. That version uses observer-independent facts, which assign
truth values to all potential measurements and are stronger than \(\AOE\); the present
LF argument uses only \(\AOE\) for events that actually occur and separates the roles of
\(\FC\) and all-subset \(\LA\).

Leegwater \cite{Leegwater2022} also combines GHZ with
Wigner's-friend-type observers, deriving a no-go theorem for
relativistic, unitary, single-outcome quantum mechanics in which the
Born rule must fail in some inertial frame. The setup shares the GHZ
and Wigner's-friend ingredients with ours, but the assumptions are relativistic
and the argument turns on frame-dependent state assignments rather than
on the absoluteness of records.

Walleghem et al. \cite{Walleghem2026} use a GHZ--Frauchiger--Renner
protocol involving three observer--superobserver pairs. They show that
the strong contextuality of the GHZ--Mermin model makes the paradox
independent of post-selection; using the four GHZ--Mermin relations, a
possibilistic Born rule, and an agreement condition between classical
agents, they derive truth and agreement no-go theorems under the
universality of quantum theory. In the present protocol a superobserver
chooses \(X\) or \(Y\), all six outcomes occur only in the all-\(Y\)
setting, and the link to the three GHZ-type settings is supplied by
\(\LA\), with \(\FC\) for the records, rather than by Born compatibility.

Zukowski and Markiewicz \cite{Zukowski2021} write down the same four relations for
pre-measurements and derive the same conflict, rendered as \(1=i\). They conclude that a
reversible measurement not followed by decoherence produces no outcome. In the language
of the present paper this is a denial of \(\AOE\) for the friends' records, reached by
building decoherence into the definition of measurement. Our theorem reaches the same
algebraic conflict under \(\AOE\) and shows that no further premise is
needed once \(\AOE\), \(\LA\) and \(\FC\) are granted for the records of the protocol.

The Frauchiger--Renner paradox \cite{FR2018} is temporal and involves
nested observer structures, with agents reasoning about one another's
observations along a causal chain; it does not require spacelike
separation. The present argument is spatial and algebraic: the
laboratories are spacelike separated, no agent reasons about another's
thought, and the contradiction follows from six numbers and a
multiplication. For a broader comparative analysis of the assumptions
behind six extended Wigner's-friend arguments, see
Ref.~\cite{Schmid2023}.

For experiments, the bipartite \(\LF\) test of Ref.~\cite{Bong2020} uses photonic friends
and superobservers. Three-laboratory Wigner's-friend circuits and LF tests on quantum
computers are discussed in Refs.~\cite{Ding2023,Zeng2025}. The Mermin inequality
\eqref{eq:mermin} of the present protocol, with the threshold \(v>\tfrac12\) for a GHZ
source, is a direct target for a future three-party experiment.

\section{Conclusion}\label{sec:conclusion}

We have constructed a deterministic Wigner's-friend argument from the
GHZ state. Three reversible QND recorders play the role of friends;
three superobservers either read a record or undo the friend's
interaction and measure a complementary Pauli observable; and quantum
mechanics fixes four perfect three-party correlations. Under \(\AOE\), \(\LA\), and \(\FC\), 
these four relations would have to
hold simultaneously in one joint distribution; this would lead to an
algebraic contradiction.

The proof uses the all-\(Y\) setting, in which
all six outcomes occur (the three records are later erased), as the
source of a joint distribution \(P_0\); the pair form of \(\LA\)
relates its pair marginals to the three GHZ-type settings with one \(X\)
and two \(Y\)'s; and \(\FC\) relates its marginal on the records to the
all-read setting. Since \(\LA\) and \(\FC\) are independently motivated,
the argument singles out \(\AOE\) among the three \(\LF\) assumptions:
if quantum mechanics is correct, the events that occur cannot all be
absolute facts.

Two structural features emerge from the construction. First, in this
scenario the multipartite \(\LF\) polytope equals the Bell polytope,
and Theorem~\ref{thm:main} provides a deterministic GHZ witness that
extracts the no-go statement directly from \(P_0\), without using
inequalities. Second, the all-subset form of \(\LA\) reduces to the
single-site form for two parties, but is strictly stronger for 
three parties: Proposition~\ref{prop:singlela}
gives an eight-setting model that satisfies \(\AOE\), \(\FC\), and
single-site \(\LA\), reproduces all quantum predictions, and violates
\(\LA\) at \(V=\{B,C\}\).

The operational counterpart of the argument is the Mermin inequality
\eqref{eq:mermin}, violated by a GHZ source whenever its visibility
\(v\) exceeds \(\tfrac12\). Together with the explicit reversible
recorder of \S\ref{sec:recorder}, this provides a concrete target for a
three-party test of the \(\LF\) assumptions on photonic or
superconducting platforms. The test is not a new inequality but
the standard three-party GHZ--Mermin measurement, with every reported
outcome being a superobserver's outcome produced by either reading
or undoing a friend's record. Existing
GHZ--Mermin hardware can therefore be adapted by adding the reversible friend
layer; a violation with all-subset \(\LA\) and \(\FC\) retained would make
\(\AOE\) untenable. This is the experimental form of the deterministic no-go
theorem. On the conceptual side, the remaining
questions are those attached to \(\AOE\) itself: which events in a run
with erased records fail to be jointly absolute, and what replaces
absoluteness, are not answered by a no-go theorem. What the theorem
establishes is that some such question must be faced.

\appendix
\renewcommand{\thesection}{\Alph{section}}
\makeatletter
\renewcommand{\@seccntformat}[1]{Appendix~\csname the#1\endcsname\quad}
\makeatother
\renewcommand{\theequation}{A\arabic{equation}}
\setcounter{equation}{0}

\section{The inequality version}\label{app:mermin}

We derive the bound \(S\le 2\) of \eqref{eq:mermin} from the local
hidden-variable model \eqref{eq:lhv}. For a deterministic assignment
\(\lambda=(f_A,f_B,f_C,y_A,y_B,y_C)\), write
\begin{equation}
X_1=f_Af_Bf_C,\quad X_2=f_Ay_By_C,\quad
X_3=y_Af_By_C,\quad X_4=y_Ay_Bf_C,
\label{eq:merminX}
\end{equation}
and \(T=X_1-X_2-X_3-X_4\). Each \(X_j\) is \(\pm1\), and
\(X_1X_2X_3X_4=+1\), so an even number of the \(X_j\) equal \(-1\).
If none do, \(T=1-1-1-1=-2\); if all four do,
\(T=-1+1+1+1=2\); if exactly two do, \(T=2\) when \(X_1=+1\) and
\(T=-2\) when \(X_1=-1\). Hence \(T\le 2\) for every deterministic
assignment. Averaging over \(\lambda\) gives
\begin{equation}
S=\sum_\lambda P_0(\lambda)T(\lambda)\le 2
\label{eq:merminbound}
\end{equation}
for every model satisfying \eqref{eq:lhv}.

\bibliographystyle{unsrtnat}
\bibliography{ghzwignerrefs}

\end{document}